\pdfoutput=1
\documentclass[preprint,12pt,authoryear]{elsarticle}

\usepackage{amssymb}
\usepackage{amsmath}
\usepackage[hyphens]{url}
\usepackage{fancyhdr}
\usepackage{pgf}
\usepackage{xcolor}
\definecolor{truthblue}{HTML}{1F4E9C}
\newcommand{\surrline}{\textcolor{black}{\rule[0.5ex]{1.8em}{0.9pt}}}
\newcommand{\truthline}{\textcolor{truthblue}{\rule[0.5ex]{0.4em}{0.7pt}\hspace{0.3em}\rule[0.5ex]{0.4em}{0.7pt}\hspace{0.3em}\rule[0.5ex]{0.4em}{0.7pt}}}
\usepackage{underscore}

\journal{Transportation Research Part C: Emerging Technologies}

\begin{document}

\begin{frontmatter}

\title{Deriving communication, navigation, and surveillance requirements from a loss-of-separation target: mixed-variable level-set estimation for decentralised UAV separation assurance}

\author[tud]{Muhammad Fazlur Rahman\corref{cor1}}
\ead{m.f.rahman@tudelft.nl}
\cortext[cor1]{Corresponding author.}

\author[itb]{Kemas Zakaria}
\author[tud]{Joost Ellerbroek}
\author[tud]{Jacco Hoekstra}

\address[tud]{Faculty of Aerospace Engineering, Delft University of Technology,
Kluyverweg 1, 2629 HS Delft, The Netherlands}
\address[itb]{Faculty of Mechanical and Aerospace Engineering, Institut Teknologi Bandung,
Jl. Ganesa No. 10, Bandung 40132, Indonesia}

\begin{abstract}
Decentralised separation assurance for uncrewed aerial vehicles (UAVs) relies on communication, navigation, and surveillance (CNS) systems to provide the state information used by conflict detection and resolution (CDR). Deriving CNS requirements therefore requires identifying combinations of performance that allow a given CDR system to meet a safety target. This paper formulates the requirement as the set of CNS configurations for which the loss-of-separation (LoS) probability does not exceed $10^{-3}$ across a specified encounter domain. Its boundary is estimated using level-set estimation with a mixed-variable Gaussian process. Analytical benchmarks demonstrate the benefit of correlating discrete categories and support the selection of dimension-wise hypersphere correlations. A campaign of 500 simulated configurations over six variables then evaluates a CDR system using Modified Voltage Potential resolution and probabilistic recovery. Velocity accuracy is the principal constraint, while shallow encounters constrain reception probability and fast head-on encounters constrain surveillance range. A practical specification is selected with a reception probability of at least 0.8, a surveillance range of at least 1.25~km, and position and velocity accuracy bounds of 30~m and 3~m/s or better. Independent simulations support this specification at the tested configurations, although uncertainty remains elsewhere in the estimated set. The framework provides a system-design tool for deriving joint CNS requirements conditional on the CDR system, uncertainty models, and encounter domain.
\end{abstract}


\end{frontmatter}



\section{Introduction}
\label{sec:introduction}

Uncrewed aerial vehicles (UAVs) are newcomers to the existing airspace. Low-altitude aerial transportation, from parcel delivery to infrastructure inspection, will bring them into this airspace in dense traffic. In Europe, U-space is the set of services that will manage this traffic, and its advanced services are expected by 2035 \citep{sesar_joint_undertaking_u-space_2023, sesar_master_plan_2025}. As newcomers, UAV operations should not pose an excessive additional risk to the existing airspace users or to people on the ground \citep{jarus_sora25_main_2024, easa_amc_gm_2025}, and they must achieve this under operational and technological uncertainties.

One of the U-space services is tactical separation assurance, which resolves the conflicts that strategic planning does not anticipate, within a short time horizon before a loss of separation (LoS). Tactical separation can be done through a decentralised and cooperative scheme. Each vehicle broadcasts its own state, and an on-board algorithm detects and resolves conflicts from the states it receives. To do so, it relies on the communication, navigation, and surveillance (CNS) systems for its perception of the surrounding traffic. Degraded navigation and communication therefore degrade separation performance since they increase the probability that a conflict between two UAVs ends in a LoS, referred to as the LoS probability. It is noteworthy that a LoS is not yet a collision.

This paper covers only the LoS part of the collision probability. Lower reception probability and lower position accuracy both lead to less safe conflict resolution between UAVs \citep{rahman_effect_2024, rahman_autonomous_2024}, and studies on crewed aircraft show a similar effect \citep{khan_surveillance_2011, langejan_effect_2016}. Thus, there exists a minimum CNS performance for which the LoS probability remains below an acceptable safety target. This paper refers to this as the CNS performance requirement.

This CNS performance requirement is not unique to UAVs. Crewed aviation characterises it as performance-based requirements, specified as a function of the separation minimum they support \citep{icao_doc9854_2005, eurocontrol_esassp_vol2_2023}. Several of these figures were agreed from operational experience. On top of that, the top-down collision risk model that justifies a subset of them only evaluates the risk at the specified values. It varies one parameter at a time, with the others fixed at their specified values, and shows how the risk changes~\citep[App.~VI]{eurocontrol_esassp_vol2_2023}.

However, varying one parameter at a time with the others fixed explores only a few possible combinations through the entire space of CNS performance. Each sweep is valid only for the fixed values of the other parameters. If one of the fixed parameters changes, every sweep has to be repeated. The number of samples therefore grows with the number of parameters. Moreover, the fixed values discretise continuous parameters before the response is known, so the sweeps potentially miss the whole boundary of safe and unsafe combination of the CNS performance.

\begin{figure}[t]
\centering
\includegraphics[width=\textwidth]{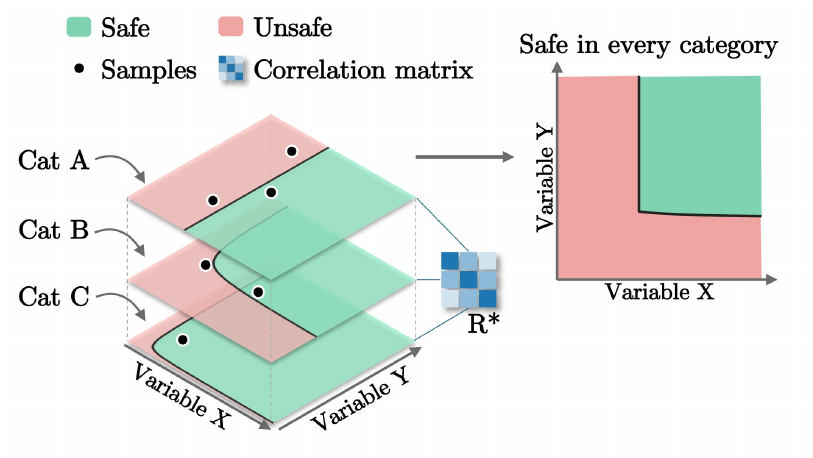}
\caption{Each plane is one category of the discrete variables. In each, the GP predicts a safe and an unsafe region, separated by the surrogate boundary. New samples go near this boundary, where the 95\% interval contains the threshold. The requirement is safe in all categories.}
\label{fig:concept}
\end{figure}

Instead of sweeping one parameter at a time, the requirement can be estimated directly from the boundary, over all parameters at once. A Gaussian process (GP) reduces the number of simulations needed to estimate this boundary by building a surrogate model \citep{zhong_active_2021, riis_explainable_2024}. Then, level-set estimation (LSE) is a technique to place the samples near the boundary where the output crosses a given threshold \citep{bryan_active_2005, gotovos_active_2013}. Existing LSE methods, however, have been applied with correlation functions of continuous variables, whereas the CNS design space also contains discrete ones, such as the position and velocity accuracy classes of Automatic Dependent Surveillance-Light (ADS-L) \citep{easa_adsl_issue2_2025}, so the boundary has to be estimated in every combination of them (Fig.~\ref{fig:concept}).

Mixed-variable GPs have been studied in \citet{pelamatti_overview_2020}, but the study focuses on prediction and optimisation, not on estimating a boundary. In the paper, the correlation techniques between the levels of the discrete variables are explored. This paper evaluates similar correlation techniques and Section~\ref{sec:related} reviews the related work on these methods.

The objective of this paper is to derive the CNS requirements of a CDR system for a prescribed LoS probability, using LSE for a mixed-variable problem. The contributions of this paper are:

\begin{enumerate}
    \item CNS requirements for UAV conflict resolution, derived from a target LoS probability as a function of the CDR system over different encounter situations.
    \item Level-set estimation with a mixed-variable GP that models the correlations between categories.
\end{enumerate}

The next section, Section~\ref{sec:background}, provides a background on the CDR under CNS uncertainty, as well as the target level of safety and Gaussian Processes. Then, Section~\ref{sec:formulation} formulates the problem considered in this paper. Section~\ref{sec:method} proceeds by describing the method used to evaluate the mixed-variable level set estimation and the CNS requirement. Section~\ref{sec:results} presents the results, Section~\ref{sec:discussion} discusses them. Finally, Section~\ref{sec:conclusion} concludes this study.

\section{Background}
\label{sec:background}

Formulating a CNS requirement means relating separation performance to a target level of safety. This section explains how the CDR system (Section~\ref{subsec:bg_cdr}), its dependence on CNS performance (Section~\ref{subsec:bg_adsl}), and UAV separation safety targets (Section~\ref{subsec:bg_targets}) inform the CNS requirement. Then, Section~\ref{sec:related} reviews the surrogate models and level-set estimation methods used in this study.

\subsection{State-based conflict detection and resolution}
\label{subsec:bg_cdr}

A CDR system predicts the trajectories of the surrounding traffic either by extrapolating their current state or from their intent \citep{ribeiro_review_2020}. A state-based system projects the current position and velocity of each aircraft along a straight line, whereas an intent-based system also uses its future waypoints. This paper assumes a state-based CDR, because ADS-L currently broadcasts the position and velocity of each vehicle without its intent (Section~\ref{subsec:bg_adsl}).

A CDR system involves three decisions: when to start a resolution manoeuvre (detection), what the manoeuvre should be (resolution), and when to end it (recovery). Deterministic conflict detection predicts the distance at the closest point of approach (CPA) and the time to first intrusion, and compares them with the separation minimum and the lookahead time. Probabilistic detection also includes the navigation uncertainty in this prediction \citep{paielli_conflict_1997, pour_probability_2019, zou_collision_2021}. Once a conflict is detected, the conflict resolution computes a manoeuvre from the perceived relative geometry.

Several state-based resolution methods exist. The Velocity Obstacle (VO) method constructs the set of ownship velocities that would lead to an intrusion and selects a new velocity outside it, usually the one closest to the current velocity \citep{fiorini_motion_1998}. The Modified Voltage Potential (MVP) instead pushes the predicted positions at the CPA apart until they lie outside the protected zone \citep{hoekstra_designing_2002}. Under position and velocity uncertainty, MVP is shown to be more robust than VO, because it maximises the predicted CPA separation rather than minimising the velocity change \citep{rahman_uncertainty_2026}. The difference is more prominent under shallow conflict angles.

The last part, recovery, relates to the decision when the ownship may return to its desired velocity. The two-criteria free-to-revert (FTR) rule allows recovery only when the predicted CPA separation exceeds the separation minimum both if the intruder keeps its current velocity and if it returns to its initial or desired velocity \citep{schaberg_decentralized_2020}. Like the past-CPA logic of the BlueSky simulator \citep{hoekstra_bluesky_2016}, this rule is based on a single observation, so a noisy estimate can permit recovery while the true separation is still unsafe. The probabilistic FTR rule includes the position and velocity uncertainty of both aircraft in this check \citep{rahman_probabilistic_2027}.

Each of the three decisions acts on the perceived state of the surrounding traffic provided by the CNS system. Therefore, the CNS requirement depends on both the chosen CDR system and the CNS performance itself. Section~\ref{subsec:bg_adsl} describes the CNS system that provides the state information, and Section~\ref{sec:formulation} motivates the CDR system used in this paper.

\subsection{CNS performance in ADS-L}
\label{subsec:bg_adsl}

This paper considers the tactical separation to function through a decentralised and cooperative scheme. Thus, the state information must be shared between the UAVs. ADS-L is a CNS system that enables UAVs to perform this separation task. Each vehicle broadcasts its own position and velocity at 1~Hz and receives the broadcasts of the vehicles around it \citep{easa_adsl_issue2_2025}. The following paragraphs describe the uncertainty that each of its three components, communication, navigation and surveillance, introduces.

Communication introduces three main uncertainties: reception probability, broadcast jitter, and latency. The reception probability reflects the degradation of radio-signal performance with distance and traffic density \citep{rahman_modelling_2025}. Jitter and latency are typically of the order of microseconds, whereas a missed reception delays the next information by at least a full broadcast interval. Reception probability is therefore chosen as the design variable, and jitter and latency are not considered.

Next is the navigation system, which provides the position and velocity of each vehicle. Besides the position and velocity, ADS-L also broadcasts their uncertainty as discrete accuracy levels, expressed as 95\% bounds. However, the shared uncertainty is given without prescribing an underlying error distribution \citep{easa_adsl_issue2_2025}. This paper therefore uses an assumed model elaborated later in Section~\ref{cns_uncertainty_model}. The levels are ordered by their error bounds. Therefore a navigation requirement can be stated as a position and velocity accuracy class.

Surveillance is intertwined with the communication and navigation systems in a dependent distributed system such as ADS-L~\citep{ribeiro_review_2020}. EUROCONTROL specifies surveillance performance in terms of, among others, the probability of update and the position error \citep{eurocontrol_esassp_vol2_2023}. In this paper, these correspond to the reception probability and the position accuracy class. The surveillance range, however, is considered as a separate characteristic.  It sets the time available to detect and resolve a conflict. For instance, a surveillance range of 1,000~m allows two UAVs on a head-on collision course at 10~m/s each a time window of 50~s, but only 10~s when they fly at 50~m/s each. Surveillance range is therefore treated as a design variable.

These three quantities determine the quality of the CDR system's perception of the surrounding traffic. The required perception performance is the one that satisfies the target level of safety for separation, reviewed in Section~\ref{subsec:bg_targets}.

\subsection{Safety targets for UAV separation}
\label{subsec:bg_targets}

For UAVs, safety targets exist in terms of fatalities per flight hour. For air risk, which covers mid-air collisions between a UAV and a crewed aircraft, SORA sets $10^{-7}$ per flight hour for operations under self-separation and see-and-avoid, mainly in uncontrolled airspace, or $10^{-9}$ when an air navigation service provider separates traffic \citep{jarus_sora25_main_2024}. BUBBLES, a SESAR research project, proposes $2.5\times10^{-7}$ fatalities per flight hour, in the air and on the ground, for mid-air collisions due to human or operational issues between any two aircraft in U-space airspace, crewed or uncrewed \citep{bubbles_d21_2022}. These targets are met by all layers of separation together.

However, unlike crewed aviation, UAV operations have no globally accepted target for tactical separation. ICAO justifies crewed separation minima against a target level of safety, such as $5\times10^{-9}$ fatal accidents per flight hour per dimension \citep{icao_doc9854_2005, icao_doc9574_2012}. For UAVs, the targets above are not allocated to the tactical layer, and SORA defers the risk of collision between two UAVs to future revisions \citep[Sec.~1.3(d)]{jarus_sora25_main_2024}. On the other hand, ASTM F3442 and BUBBLES evaluate the safety of given CNS performance in fixed scenarios \citep{astm_f3442_2020, bubbles_d21_2022}, but neither gives a tactical LoS threshold or the acceptable CNS performance for a given CDR system. This paper therefore assumes a threshold per encounter, as elaborated in Section~\ref{sec:threshold}. The methodology used in this paper remains agnostic to the assumed threshold.

\subsection{Surrogate models and level-set estimation}
\label{sec:related}

Simulation studies in transportation use surrogate models to reduce the number of simulations. Gaussian processes are a common choice because they give a prediction together with its uncertainty \citep{rasmussen_gaussian_2006}. They have been used to predict the outputs of an air traffic management simulator, with samples selected by active learning \citep{riis_explainable_2024}, as well as for design optimisation \citep{zhong_active_2021, fakhrmoosavi_stochastic_2022, li_simulation-based_2022}. A requirement, in contrast, is the boundary of the set of designs that meet a threshold.

Such a requirement has been derived for CNS performance. One study inverts an analytical collision-risk model built on protection volumes, without any CDR system \citep{bijjahalli_unified_2022}. For sense-and-avoid surveillance, another study relates the error of the predicted closest approach to collision risk analytically \citep{edwards_determining_2017}. Their model assumes a single avoidance manoeuvre at a fixed time, as a cheaper alternative to Monte Carlo simulation. They note that detection and resolution logic can only be represented in simulation. This paper derives it by simulating the CDR system under CNS uncertainty, using a surrogate model to sample efficiently and find the minimum performance.

Level-set estimation (LSE) provides a solution to the boundary search by selecting samples such that the surrogate model becomes accurate near the threshold. An acquisition function, called the straddle, selects the point where the prediction is close to the threshold and its uncertainty is large \citep{bryan_active_2005}. A later algorithm classifies points once their confidence interval lies on one side of the threshold and proves its accuracy for a known GP \citep{gotovos_active_2013}. In the level-set estimation studies, the points below the threshold form the \emph{sublevel set} and those above it the \emph{superlevel set}. The same ideas have been applied to the safety validation of black-box systems \citep{moss_bayesian_2023}. These algorithms run on finite sets of candidate points with different correlation functions, but none of these studies addresses how the different categories of discrete variables should be correlated.

The CNS design space in consideration for this paper consists not only of continuous variables, but also of discrete ones. Therefore, mixed-variable GPs are required to model correlations between discrete levels while accounting for the continuous variables \citep{pelamatti_overview_2020}. To the knowledge of the authors, level-set estimation has not been combined with a mixed-variable GP. This paper therefore combines the straddle acquisition function with the different discrete variable correlation techniques. Then, the best performing among those correlation techniques is selected to derive the CNS requirement under a mixed continuous-discrete variable formulation.
\section{Problem Formulation}
\label{sec:formulation}

This section describes the problem considered in this paper. The first section, Section~\ref{subsec:variables}, provides the scope of the paper with six variables. Then, the CNS uncertainty model used in the simulation is explained in Section~\ref{cns_uncertainty_model}. Section~\ref{subsec:encounter} describes the encounters. Finally, Section~\ref{sec:threshold} sets a target on the LoS probability. The CNS requirement is then the boundary of the set of designs that meet this target.

\subsection{Scope and design variables}
\label{subsec:variables}

The scope of this paper is the CNS performance required for a specific CDR system to maintain a low probability of loss of separation. The CNS system is based on ADS-L and both aircraft have the same CNS performance. The encounters are pairwise and horizontal, with the two aircraft flying at the same initial speed. Within this scope, the requirement is expressed in six design variables.

Table~\ref{tab:design_variables_formulation} describes the six design variables. The first four variables describe the CNS performance. The position and velocity accuracy classes of ADS-L are discrete, following the accuracy classes defined in the ADS-L message standard. The reception probability and surveillance range are continuous.

The other two variables describe the encounter. The relative heading is continuous from $2^{\circ}$ to $180^{\circ}$. This range includes shallow encounters, which are challenging for conflict resolution \citep{rahman_autonomous_2024}. Headings from $180^{\circ}$ to $360^{\circ}$ are not needed, because the CDR system acts symmetrically on both sides. The speed class is discrete, with three assumed cruise speeds. A multirotor type cruises at 20~kt (10.3~m/s), and two fixed-wing types at 40 and 60~kt (20.6 and 30.9~m/s).

\begin{table}[htbp]
\centering
\caption{Design variables, their types, and their ranges or levels.}
\label{tab:design_variables_formulation}
\begin{tabular}{lll}
\hline
Design variable & Type & Range or levels \\
\hline
Position accuracy (95\% bound) & Discrete & 3, 10, 30, 92.6~m \\
Velocity accuracy (95\% bound) & Discrete & 1, 3, 10~m/s \\
Reception probability & Continuous & 0.10--1.00 \\
Surveillance range & Continuous & 300--15{,}000~m \\
Relative heading & Continuous & $2^\circ$--$180^\circ$ \\
Speed class & Discrete & 20, 40, 60~kt \\
\hline
\end{tabular}
\end{table}

The CDR system is fixed throughout this paper. State-based conflict detection (CD) is used, with the Modified Voltage Potential (MVP) for conflict resolution and probabilistic free-to-revert (FTR) as the recovery criterion \citep{rahman_probabilistic_2027}. The state-based conflict detection is deterministic and declares a conflict when the condition of Eq.~\eqref{eq:cd_deterministic} is satisfied. The closest point of approach (CPA) and the intrusion times are given by Eqs.~\eqref{eq:tcpa}--\eqref{eq:tout}. It is chosen because detection is repeated at every update, allowing a conflict missed at one update to be detected at a later update \citep{rahman_uncertainty_2026}. MVP is chosen because it was shown to be more robust than the Velocity Obstacle (VO) method under position and velocity uncertainty \citep{rahman_uncertainty_2026}. Lastly, probabilistic FTR, which permits recovery only when Eq.~\eqref{eq:ftr_probabilistic} is satisfied, is chosen because it improves the safety performance of the CDR system \citep{rahman_probabilistic_2027}.

\begin{equation}
\label{eq:cd_deterministic}
\left( \lVert \mathbf{d}_\mathrm{CPA} \rVert < R_\mathrm{PZ} \right)
\land \left( t_\mathrm{in} < t_\mathrm{lookahead} \right)
\land \left( t_\mathrm{out} > 0 \right)
\end{equation}

\begin{align}
t_\mathrm{CPA}
&= \frac{\mathbf{V}_\mathrm{rel} \cdot \mathbf{x}_\mathrm{rel}}
{\lVert \mathbf{V}_\mathrm{rel} \rVert^{2}},
\qquad
\mathbf{d}_\mathrm{CPA}
= \mathbf{x}_\mathrm{rel} - t_\mathrm{CPA}\mathbf{V}_\mathrm{rel}
\label{eq:tcpa} \\
t_\mathrm{in}
&= t_\mathrm{CPA}
- \frac{\sqrt{R_\mathrm{PZ}^{2}
- \lVert \mathbf{d}_\mathrm{CPA} \rVert^{2}}}
{\lVert \mathbf{V}_\mathrm{rel} \rVert}
\label{eq:tin} \\
{t_\mathrm{out}}
&{= t_\mathrm{CPA}
+ \frac{\sqrt{R_\mathrm{PZ}^{2}
- \lVert \mathbf{d}_\mathrm{CPA} \rVert^{2}}}
{\lVert \mathbf{V}_\mathrm{rel} \rVert}}
\label{eq:tout}
\end{align}

\begin{equation}
\label{eq:ftr_probabilistic}
\mathrm{P}\left(
\lVert \mathbf{d}_{\mathrm{CPA},j} \rVert > R_\mathrm{PZ}
\right) > \gamma,
\qquad j \in \{1,2\}
\end{equation}

In these equations, $R_\mathrm{PZ}$ is the radius of the protected zone and $t_\mathrm{lookahead}$ is the look-ahead time. The vector $\mathbf{x}_\mathrm{rel}$ is the intruder position relative to the ownship. The relative velocity $\mathbf{V}_\mathrm{rel}$ is defined as the ownship velocity minus the intruder velocity, consistent with Eq.~\eqref{eq:tcpa}. The times $t_\mathrm{in}$ and $t_\mathrm{out}$ mark entry into and exit from the protected zone under constant relative velocity. The condition $t_\mathrm{out}>0$ excludes conflicts entirely in the past. The parameter $\gamma$ is the recovery probability threshold, set to $\gamma=0.999$ in this study.

The ownship returns to its desired velocity only when Eq.~\eqref{eq:ftr_probabilistic} is satisfied in both cases. These cases assume that the intruder keeps its current velocity ($j=1$) or returns to its desired velocity ($j=2$).

\subsection{CNS uncertainty model}
\label{cns_uncertainty_model}

The four CNS variables decide the perception of each aircraft about the other. Communication and surveillance performance decide whether a message arrives or not. Each broadcast is received with probability $p_{\mathrm{rec}}$, independent of the other broadcasts, as long as the two aircraft are within the surveillance range $R_{\mathrm{surv}}$. This reception probability resembles that of ADS-B \citep{rahman_modelling_2025}. Other broadcast uncertainty such as broadcast jitter and latency are neglected, because their effect is much smaller than that of a missed message. The reception probability is also taken as constant within an encounter, because too few data are available to model how it varies with distance or interference due to traffic. The implications are discussed in Section~\ref{sec:discussion_limitations}. The effective reception probability is therefore
\begin{equation}
\label{eq:prec_eff}
    p_{\mathrm{rec,eff}} =
    \begin{cases}
        p_{\mathrm{rec}}, & d_{oi} \leq R_{\mathrm{surv}}, \\
        0, & d_{oi} > R_{\mathrm{surv}},
    \end{cases}
\end{equation}
where $d_{oi}$ is the distance between the ownship and the intruder.

The navigation uncertainty represents how accurate a received message is. The broadcast position and velocity of each aircraft $a \in \{o,i\}$, the ownship ($o$) or the intruder ($i$), are isotropic two-dimensional Gaussian random variables, with errors drawn independently between aircraft and across broadcasts,
\begin{equation}
    \mathbf{x}_a \sim \mathcal{N}(\boldsymbol{\mu}_{x,a}, \sigma_{x,a}^{2} I_2),
    \qquad
    \mathbf{v}_a \sim \mathcal{N}(\boldsymbol{\mu}_{v,a}, \sigma_{v,a}^{2} I_2),
\end{equation}
where $\boldsymbol{\mu}_{x,a}$ and $\boldsymbol{\mu}_{v,a}$ are the true position and velocity, $\sigma_{x,a}$ and $\sigma_{v,a}$ the standard deviations, and $I_2$ the $2\times2$ identity matrix. This is a common assumption in probabilistic state estimation and conflict detection \citep{thrun_probabilistic_2002, paielli_conflict_1997, pour_probability_2019, dai_probabilistic_2024}. Independence between aircraft may be conservative with respect to relative-position uncertainty, as shared navigation errors can partially cancel in the relative position \citep{duan_flight_2013}. The 95\% radial bound of such an error is $2.448\sigma$, so each ADS-L accuracy class, given as a 95\% bound $A_{95}$, maps to $\sigma = A_{95}/2.448$. For instance, the position accuracy class of 30~m corresponds to $\sigma \approx 12.3$~m.

\subsection{Encounter model}
\label{subsec:encounter}

Each encounter is pairwise and horizontal, between two aircraft of the same speed class. The pairwise encounter is chosen because, in random traffic, multiple simultaneous conflicts involving one or more common aircraft are very unlikely \citep{jenie_selective_2015}. The conflict angle ranges from $2^\circ$ to $180^\circ$. Both aircraft belong to the same speed class, because the lowest relative velocity, which occurs at equal speeds and shallow conflict angles, is the most challenging encounter condition \citep{rahman_uncertainty_2026}. At $0^\circ$, two aircraft of the same speed class fly in the same direction at the same speed, so their distance does not change and no conflict occurs.

The two aircraft are spawned on a collision course, with a projected distance at closest point of approach of zero. This geometry is chosen because it is the most challenging case. The aircraft require the largest manoeuvre to resolve the conflict compared to other projected distance at closest point of approach. In this geometry, the resolution can turn the aircraft either left or right, so under navigation uncertainty it can reverse its direction \citep{rahman_uncertainty_2026}.

Without resolution, a LoS is set to occur 400~s after the spawn. A LoS occurs when the distance between the two aircraft falls below $R_\mathrm{PZ}=150$~m, a value chosen as an example. The lookahead time of 300~s is deliberately shorter than these 400~s such that navigation uncertainty can then trigger a false detection before the true conflict actually occurs. The turn rate is limited to 15~deg/s, to reflect the limited manoeuvrability of UAVs.

\subsection{Performance target and acceptable set}
\label{sec:threshold}

Each encounter either ends in a LoS or not. Since no target for the LoS probability of UAVs is agreed, this study assumes a value. A CNS performance is considered safe when the probability that an encounter ends in a LoS is at most $\tau=10^{-3}$. This probability is estimated by Monte Carlo simulation with $10^{5}$ encounters per design, chosen to keep the Monte Carlo error small near the threshold at an acceptable computational cost. The Gaussian process takes this error as observation noise (Eq.~\eqref{eq:mc_se}, Section~\ref{sec:blackbox}). The effect of a stricter threshold and of modelling this error is discussed in Section~\ref{sec:discussion_limitations}.

Because every encounter starts in conflict, the target is not a flight-hour target. Reaching one would also need the rate of conflicts per flight hour, the probability that a LoS becomes a collision, and its consequences, which depend on strategic measures, collision avoidance and the population on the ground \citep{bubbles_d21_2022}. This paper therefore does not claim compliance with a flight-hour target.

A point of the design space, $\mathbf{w}=(\mathbf{c},\mathbf{e})$, combines a CNS configuration $\mathbf{c}$ with an encounter $\mathbf{e}$. The configuration consists of the two accuracy classes, the reception probability and the surveillance range. The encounter consists of the relative heading and the speed class, whose ranges in Table~\ref{tab:design_variables_formulation} form the set $\mathcal{E}$. For the fixed CDR system, $p_{\mathrm{LoS}}(\mathbf{w})$ is the probability that an encounter at $\mathbf{w}$ ends in a LoS. The acceptable set and the set of requirements are then
\begin{align}
    \mathcal{A}_{\tau} &= \left\{\mathbf{w} : p_{\mathrm{LoS}}(\mathbf{w}) \leq \tau\right\},
    \label{eq:acceptable_design_set} \\
    \mathcal{R}_{\tau} &= \left\{\mathbf{c} : (\mathbf{c},\mathbf{e}) \in \mathcal{A}_{\tau} \text{ for every } \mathbf{e}\in\mathcal{E}\right\}.
    \label{eq:requirement_set}
\end{align}

The LSE of Section~\ref{sec:method} estimates the boundary of $\mathcal{A}_{\tau}$ over all six variables. A configuration in $\mathcal{R}_{\tau}$ must be acceptable in every encounter, so the encounters with the highest LoS probability decide $\mathcal{R}_{\tau}$. The requirement is a set rather than one value per variable, because the variables can compensate for each other. The boundary of $\mathcal{R}_{\tau}$ is the minimum CNS performance, and a single requirement value for each CNS variable can be derived from it.

\section{Method}
\label{sec:method}

\begin{figure}[htbp]
\centering
\includegraphics[width=\textwidth]{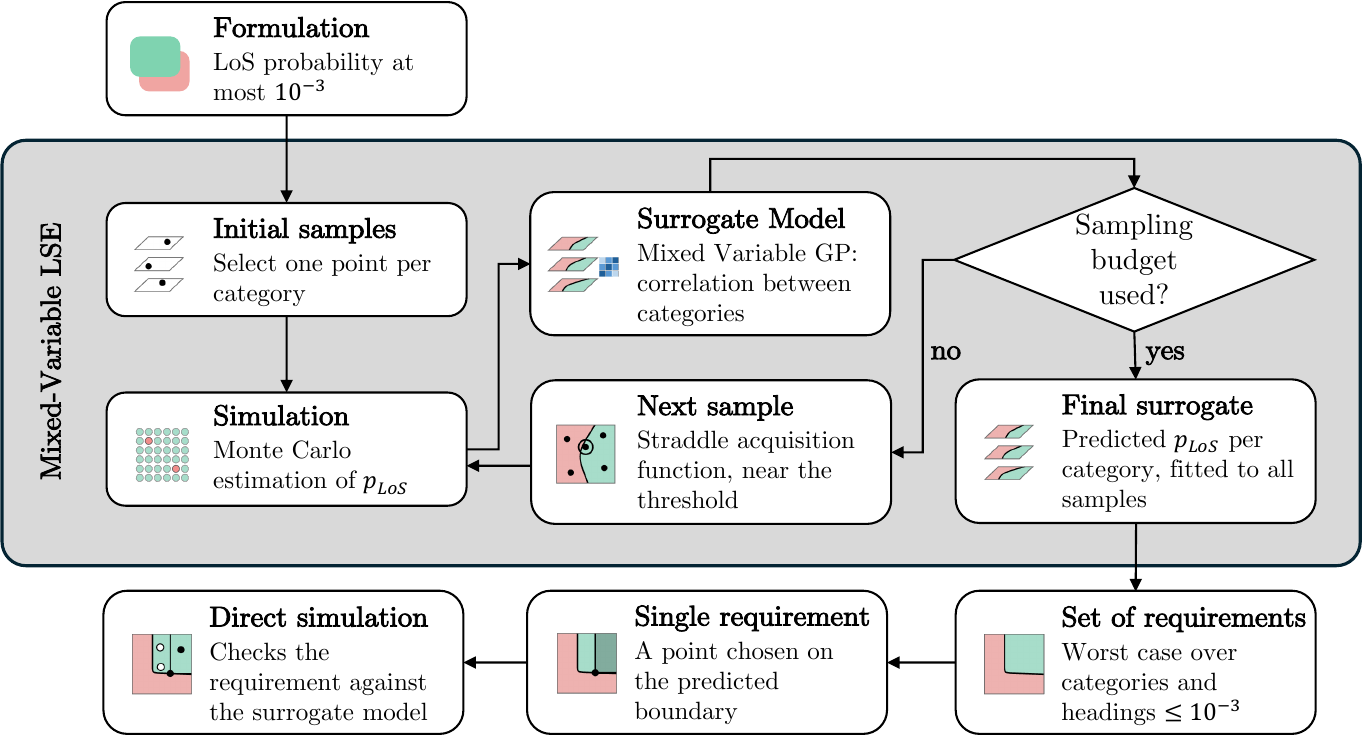}
\caption{Mixed-variable LSE simulates one sample at a time near the predicted boundary, until the maximum number of samples is reached. The final surrogate model provides the requirements as the worst case over categories and headings, and one is checked by direct simulation.}
\label{fig:workflow}
\end{figure}

Fig.~\ref{fig:workflow} describes the workflow to estimate the CNS requirements from simulated samples. The workflow starts from one initial sample per category, and each sample is simulated to estimate its LoS probability. Then, a mixed-variable Gaussian process (GP) is fitted to all simulated samples, resulting in the surrogate model of the LoS probability. The acquisition function selects the next sample from the candidate points, choosing the one that is near the threshold and most uncertain. After the next sample is simulated, the surrogate model is refitted, and this loop repeats until the fixed number of samples is reached. The final surrogate model provides the set of requirements, and a single requirement can be chosen from this set. Finally, the surrogate model and the single requirement are validated by comparing it with direct simulation.

An important part of the method is the discrete correlation of the surrogate model. It sets how strongly two categories are correlated. Four techniques are considered, which have been compared by \citet{pelamatti_overview_2020} for modelling accuracy, but not for estimating a boundary. These techniques are first compared on analytical test-cases with a known boundary, which are described in~\ref{app:testcases}. The technique that performs best on these test-cases is then used to estimate the CNS requirements.

\subsection{Samples and LoS probability estimate}
\label{sec:blackbox}

The LSE starts from a set of initial samples. One point is drawn at random in each category, such that every combination of the discrete variables is represented before the surrogate model is first fitted. These initial points are then simulated, and a point becomes a sample once it is simulated.

The simulator is based on BlueSky \citep{hoekstra_bluesky_2016}. Its input is one combination of the design variables, and its output is the estimated LoS probability $\hat{P}$. Over the design space, $\hat{P}$ ranges from values close to one for unsafe designs to values so small that no encounter ends in a LoS. Such values occur, for instance, at a high reception probability with a long surveillance range and high position and velocity accuracy. This wide range of output raises two problems, the scale of the output and samples in which no LoS occurs.

Fitting one surrogate model to values that differ by several orders of magnitude is numerically difficult. A surrogate model is fitted by reducing the absolute difference between its prediction and the output, in the same way everywhere in the design space. Without a transformation, an error of 0.01 is therefore equally acceptable for every sample. However, for an unsafe design with an output of 0.9, this error is about 1\% and is negligible. On the other hand, for a design at the threshold of $10^{-3}$, the same error is ten times the output itself. To avoid this, the output is transformed to the logarithmic scale, and the surrogate model is fitted to $y=\log_{10}\hat{P}$. On this scale, an error of 0.01 is about 2\% of the output, whether the output is 0.9 or $10^{-3}$.

The logarithm poses a problem when no LoS occurs in a sample, since the logarithm of zero is undefined. With $N=10^{5}$ encounters per sample, a combination of CNS variable and encounter geometry with a LoS probability of $10^{-6}$ most likely has no LoS at all in the simulation. Resolving such designs would need many more encounters per sample, which raises the computational cost. Rare-event simulation could reduce the computational load, and it is discussed as a limitation in Section~\ref{sec:discussion}.

Instead, a small deliberate bias is introduced, and the estimate adds half a count to both outcomes,
\begin{equation}
    \hat{P} = \frac{k+\tfrac{1}{2}}{N+1},
    \label{eq:p_hat}
\end{equation}
for $k$ LoS in $N$ encounters. This $\hat{P}$ is the posterior mean \citep[Example~7.2.14]{casella_statistical_2002} under the Jeffreys prior \citep[Sec.~3.1.3]{brown_interval_2001}. A sample with no LoS then has $\hat{P}=0.5/(N+1)\approx5\times10^{-6}$, the lowest possible estimate. This raises the estimate of the safest designs, which is conservative, and these samples remain more than two orders of magnitude below the threshold. Near the threshold, with about one hundred LoS, the half count shifts $\hat{P}$ by only about 0.5\%. This bias is therefore acceptable, since the interest is in the boundary.

The LoS probability is estimated from a finite number of encounters, so each $\hat{P}$ has a Monte Carlo error. A GP suits this well, since it can treat each output as a measurement whose noise is known \citep{rasmussen_gaussian_2006}. The same treatment is used to estimate safety requirements for perception systems from Monte Carlo simulation \citep{katz_efficient_2023}. However, a GP assumes a Gaussian error, while the number of LoS follows a binomial distribution. The standard error of $\hat{P}$ is then $\sqrt{\hat{P}(1-\hat{P})/N}$. Near the threshold, about one hundred LoS make this binomial distribution close to a Gaussian, so the assumption is approximately valid in this region. Far below the threshold, with few or no LoS, the assumption is poor. Nonetheless, these samples have a large error and thus have little influence on the boundary estimated by the surrogate model.

To convert this standard error to the logarithmic scale, it is divided by $\hat{P}\ln 10$, a first-order approximation known as the delta method \citep[Sec.~5.5.4]{casella_statistical_2002}. The standard error of $y$ is therefore
\begin{equation}
    \epsilon = \frac{1}{\ln 10}\sqrt{\frac{1-\hat{P}}{N\hat{P}}}.
    \label{eq:mc_se}
\end{equation}
At the threshold, with about one hundred LoS, $\epsilon\approx0.04$, which corresponds to a 95\% interval from $0.8\times10^{-3}$ to $1.2\times10^{-3}$. The error increases as the LoS probability decreases.

\subsection{Mixed-variable level set estimation}
\label{sec:mixed-gp}

\begin{figure}[htbp]
\centering
\includegraphics[width=\textwidth]{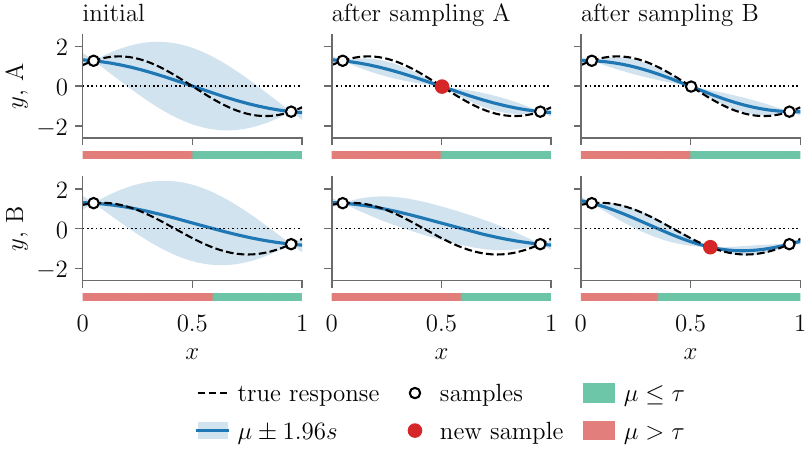}
\caption{Illustrative mixed-variable level-set estimation with two categories, A and B, and threshold $\tau=0$. Columns: initial surrogate model, then after sampling A and after sampling B. Rows: predicted sublevel set $\mu\le\tau$. The discrete correlation between A and B allows a sample in one category to update the surrogate model in the other.}
\label{fig:mixed_lse_example}
\end{figure}

Figure~\ref{fig:mixed_lse_example} illustrates mixed-variable LSE with one continuous variable $x$ and one discrete variable $z$ with two categories, A and B. The aim is to estimate the sublevel set $y\le\tau$ in both categories, with threshold $\tau=0$. Starting from two samples per category, an additional sample in A updates the predictions in both categories through their discrete correlation. Although no direct sample is taken for category B, the sample from category A narrows the uncertainty in B thanks to the discrete correlation. A subsequent sample in B likewise updates both surrogates. The coloured strips show how the predicted sublevel set $\mu\le\tau$ evolves as samples are added.

The surrogate model is a GP that predicts the output of a point, together with the modelling uncertainty of that prediction \citep{rasmussen_gaussian_2006, pelamatti_overview_2020}. The point $\mathbf{w}$ of Section~\ref{sec:threshold} is written here as $\mathbf{w}=(\mathbf{x},\mathbf{z})$, with $q$ continuous variables $\mathbf{x}$ and $r$ discrete variables $\mathbf{z}$. The output is modelled as a constant $\beta$ plus a stationary error process with variance $\sigma^{2}$ and a mixed-variable correlation function $R^{*}$. The prediction and its modelling uncertainty, a mean squared error, are
\begin{align}
    \mu(\mathbf{w}) &= \beta + \sigma^{2}\boldsymbol{\psi}_X(\mathbf{w})^{\top}\mathbf{C}^{-1}\left(\mathbf{y}-\beta\mathbf{1}\right),
    \label{eq:gp_mean} \\
    s^{2}(\mathbf{w}) &= \sigma^{2}\left(1 - \sigma^{2}\boldsymbol{\psi}_X(\mathbf{w})^{\top}\mathbf{C}^{-1}\boldsymbol{\psi}_X(\mathbf{w})\right),
    \label{eq:gp_var} \\
    \mathbf{C} &= \sigma^{2}\mathbf{R}^{*}+\mathrm{diag}(\epsilon_1^{2},\dots,\epsilon_n^{2}),
    \label{eq:gp_cov}
\end{align}
where $\mathbf{R}^{*}$ is the $n\times n$ correlation matrix of the training data set $X$, with $R^{*}_{i,j}=R^{*}(\mathbf{w}_i,\mathbf{w}_j)$. The vector $\boldsymbol{\psi}_X(\mathbf{w})$ contains the correlations between $\mathbf{w}$ and each sample, $\psi_{X,i}(\mathbf{w})=R^{*}(\mathbf{w},\mathbf{w}_i)$. The diagonal term of $\mathbf{C}$ contains the Monte Carlo error $\epsilon_i$ of each sample, from Eq.~\eqref{eq:mc_se}. With this term, the prediction does not interpolate the samples exactly, but may deviate from each within its Monte Carlo error. The correlation function $R^{*}$ contains hyperparameters, which are introduced in Eq.~\eqref{eq:sq_exp} and Table~\ref{tab:mixed_methods}. They are estimated together with $\sigma^{2}$ by maximising the likelihood of the samples. For given hyperparameters, $\beta$ is computed directly as a weighted mean of the outputs $\mathbf{y}$.

The mixed correlation function $R^{*}$ has a continuous part and a discrete part. The continuous part is the squared-exponential correlation function
\begin{equation}
    R(\mathbf{x},\mathbf{x}') = \exp\!\Big(-\sum_{u=1}^{q}\eta_u\,(x_u-x'_u)^{2}\Big),
    \label{eq:sq_exp}
\end{equation}
with one hyperparameter $\eta_u$ per variable. In Eq.~\eqref{eq:sq_exp}, each continuous variable is normalised to $[0,1]$.

The relative heading and the surveillance range are scaled logarithmically. Earlier studies showed that the relative heading affects the LoS probability through the relative speed between the aircraft \citep{rahman_autonomous_2024, rahman_probabilistic_2027}. For two aircraft with equal speed $v$, the relative speed is $2v\sin(\theta/2)\approx v\theta$ at small relative headings $\theta$ in radians. A small absolute change in heading therefore produces a larger relative change in relative speed at shallow encounters. Similarly, the warning time, the time between the first reception of the intruder and the LoS, increases approximately linearly with surveillance range. Increasing the range from 500 to 1000~m doubles the warning time, whereas increasing it from 4500 to 5000~m adds only about 11\%. Logarithmic scaling represents equal relative changes as equal steps.

The discrete part of the correlation function defines the correlation between two points that belong to different categories. Four techniques for this part are compared in Section~\ref{sec:toy}, as described by \citet{pelamatti_overview_2020}. Table~\ref{tab:mixed_methods} summarises the four techniques and lists the equation of each. Except for the category-wise technique, the discrete part multiplies the continuous part in Eq.~\eqref{eq:sq_exp} to form the mixed correlation function.

\begin{table}[htbp]
\centering
\small
\caption{The four techniques for the discrete part of $R^{*}$ compared in Section~\ref{sec:toy}, as described by \citet{pelamatti_overview_2020}. The last column counts the hyperparameters of the discrete part. Here, $m$ is the number of categories, $r$ the number of discrete variables, and $b_v$ the number of levels of variable $v$.}
\label{tab:mixed_methods}
\begin{tabular}{p{0.24\textwidth}p{0.40\textwidth}cc}
\hline
Technique & Correlation between two categories & Eq. & Hyperparameters \\
\hline
Category-wise & None, one independent GP per category & \eqref{eq:cw} & $m$ separate GPs \\
Direct conversion & Levels coded as numbers, treated as continuous & \eqref{eq:dc} & $r$ \\
Gower distance & Same or different level only & \eqref{eq:gower} & $r$ \\
Hypersphere (dim.-wise) & A matrix of correlations between the levels of each discrete variable & \eqref{eq:hs_dim} & $\sum_{v} b_v(b_v-1)/2$ \\
\hline
\end{tabular}
\end{table}

The first technique, the category-wise, fits one independent GP to the samples of each category,
\begin{equation}
    R^{*}(\mathbf{w},\mathbf{w}') =
    \begin{cases}
        R_{\mathbf{z}}(\mathbf{x},\mathbf{x}') & \text{if } \mathbf{z}=\mathbf{z}',\\
        0 & \text{otherwise},
    \end{cases}
    \label{eq:cw}
\end{equation}
where each category $\mathbf{z}$ has its own $\eta_u$, $\beta$ and $\sigma^{2}$. A sample in one category therefore has no influence on the prediction in another. Every category must be learned from its own samples \citep{pelamatti_overview_2020}.

The second technique is direct conversion, which encodes each level as a number $\tilde z_v\in[0,1]$. This number is the rescaled level value when the levels are numerical, and the rescaled position of the level in its list otherwise. The technique multiplies Eq.~\eqref{eq:sq_exp} by one exponential factor per discrete variable,
\begin{equation}
    R^{*}(\mathbf{w},\mathbf{w}') = R(\mathbf{x},\mathbf{x}')\prod_{v=1}^{r}\exp\!\big(-\eta_{q+v}\,(\tilde z_v-\tilde z'_v)^{2}\big).
    \label{eq:dc}
\end{equation}
This is the direct conversion formulation of \citet{pelamatti_overview_2020} with $p=2$ and the constant scale factors included in $\eta$. The technique assumes an order and a distance between the levels, which is physically meaningful for the ordered accuracy and speed classes of the CNS problem.

The third technique is based on the Gower distance. Its Kronecker delta $\delta_{z_v z'_v}$ only indicates whether two levels are the same or not. The technique also multiplies Eq.~\eqref{eq:sq_exp} by one exponential factor per discrete variable,
\begin{equation}
    R^{*}(\mathbf{w},\mathbf{w}') = R(\mathbf{x},\mathbf{x}')\prod_{v=1}^{r}\exp\!\big(-\eta_{q+v}\,(1-\delta_{z_v z'_v})\big).
    \label{eq:gower}
\end{equation}
The Gower formulation also follows \citet{pelamatti_overview_2020}, with the constant scale factors included in $\eta$. Unlike direct conversion, this discrete correlation assumes no order on the levels. It treats every pair of different levels as equally correlated.

The last technique is based on the hypersphere decomposition. Instead of deriving the correlation from a distance between levels, it assigns a correlation to each pair of categories \citep{zhou_simple_2011},
\begin{equation}
    R^{*}(\mathbf{w},\mathbf{w}') = R(\mathbf{x},\mathbf{x}')\,T_{\mathbf{z},\mathbf{z}'},
    \qquad \mathbf{T}=\mathbf{L}\mathbf{L}^{\top},
    \label{eq:hs_full}
\end{equation}
where $\mathbf{T}$ is an $m\times m$ matrix. The rows of the lower-triangular matrix $\mathbf{L}$ are points on a unit hypersphere,
\begin{equation}
    l_{k,s} = \cos\alpha_{k,s}\prod_{t=1}^{s-1}\sin\alpha_{k,t}\quad (s<k),
    \qquad
    l_{k,k} = \prod_{t=1}^{k-1}\sin\alpha_{k,t},
    \label{eq:hs_angles}
\end{equation}
with angles $\alpha_{k,s}\in(0,\pi)$ as hyperparameters. This keeps $\mathbf{T}$ positive definite with a unit diagonal, as required for a valid and invertible correlation matrix $\mathbf{R}^{*}$ of the GP.

The full hypersphere decomposition requires $m(m-1)/2$ angles. For the CNS requirement problem with 36 categories, this amounts to 630 hyperparameters to be estimated. With this many hyperparameters, the maximum likelihood optimisation becomes high-dimensional and difficult to solve \citep{pelamatti_overview_2020}. The full form is therefore not used in this study.

The dimension-wise hypersphere decomposition avoids this issue with one $b_v\times b_v$ matrix $\mathbf{T}_v$ per discrete variable \citep{zhou_simple_2011},
\begin{equation}
    R^{*}(\mathbf{w},\mathbf{w}') = R(\mathbf{x},\mathbf{x}')\prod_{v=1}^{r}T_{v}(z_v,z'_v),
    \qquad \mathbf{T}_v=\mathbf{L}_v\mathbf{L}_v^{\top},
    \label{eq:hs_dim}
\end{equation}
where each $\mathbf{L}_v$ is built as in Eq.~\eqref{eq:hs_angles}.

For the CNS requirement problem, this reduces the number of angles estimated by maximum likelihood from 630 to 12. As a trade-off, the correlation between categories is theoretically less accurate \citep{pelamatti_overview_2020}. Interactions between the discrete variables are not represented. For example, the correlation between position accuracies of 3 and 30~m is the same in every speed class. However, the full decomposition requires 630 angles, too many hyperparameters to estimate by maximum likelihood, so the dimension-wise form is a favourable trade-off for problems with many categories. Its boundary is compared with direct simulation in Section~\ref{sec:cns_requirement_estimation}.

\subsection{Acquisition function and stopping criterion}
\label{sec:acquisition}

The surrogate model is refined one sample at a time. After the initial samples, the next sample is chosen with the straddle acquisition function \citep{bryan_active_2005},
\begin{equation}
    a(\mathbf{w}) = \kappa\, s(\mathbf{w}) - \left|\mu(\mathbf{w}) - \log_{10}\tau\right|,
    \qquad \kappa = 1.96,
    \label{eq:straddle}
\end{equation}
with $\log_{10}\tau=-3$, from the assumed target LoS probability of $10^{-3}$. At every iteration, the surrogate model is refitted and $a$ is evaluated on a fixed set of candidate points in every category. The candidate with the largest straddle is then chosen as the next sample and simulated. This loop repeats until the stopping criterion of 500 samples is reached, including the 36 initial samples. The surrogate model fitted to all samples is the final surrogate model.

The sign of the straddle shows whether a point is classified. It is positive when the 95\% interval $\mu\pm\kappa s$ contains the threshold, which means the surrogate model cannot classify the point with 95\% confidence. When the value is negative, the threshold lies outside this interval, and the point is classified. The largest straddle over the candidate points $\mathcal{C}$ that have not been simulated is called the \emph{maximum straddle},
\begin{equation}
    a_{\max} = \max_{\mathbf{w}\in\mathcal{C}} a(\mathbf{w}).
    \label{eq:max_straddle}
\end{equation}
It is positive while at least one candidate sample is unclassified, and negative once all candidates are classified. The maximum straddle is thus a proxy for the convergence of the classification.

\subsection{Set of requirements and single requirement}
\label{sec:reading}

The final surrogate model predicts the acceptable region of the design space, where the LoS probability does not exceed $\tau=10^{-3}$, as defined in Section~\ref{sec:threshold}. From this prediction, the set of requirements is derived for the four CNS variables. A CNS configuration belongs to the set when $\mu\leq\log_{10}\tau$ for every relative heading and every speed class.

The set of requirements is derived in two steps, first for the discrete accuracy classes and then for the continuous variables. A pair of position and velocity accuracy classes is kept only when at least one combination of reception probability and surveillance range is acceptable for every relative heading and every speed class. A pair without such a combination is removed from the set, since no reception probability or surveillance range can compensate for its inaccuracy. For each included pair, the set of requirements is then the region of reception probability and surveillance range on the acceptable side of the predicted boundary.

The GP also provides the modelling uncertainty $s$ of each prediction. For each configuration, $s$ is taken at the heading and speed class with the highest predicted LoS probability. This modelling uncertainty indicates where the predicted LoS is less certain.

A set of requirements still contains a trade-off between the CNS variables, which can be inconvenient in practice. A single requirement, one value per CNS variable, can therefore be derived from the set. It is chosen such that every configuration with equal or better performance in each CNS variable also belongs to the safe set. Here, better performance means a higher reception probability, a longer surveillance range, and a smaller position or velocity error.

The single requirement sets the minimum CNS performance, with a margin for the uncertainty of the surrogate model. At its corner, the one-sided 95\% upper bound $\mu+1.645\,s$ must not exceed $\log_{10}\tau$ for every included accuracy pair, relative heading and speed class. The factor 1.645 is the one-sided 95\% quantile of the standard normal distribution. The uncertainty $s$ differs between accuracy pairs, because some have fewer samples near the threshold. A pair with a lower $\mu$ but a larger $s$ can then have the largest $\mu+1.645\,s$. The criterion therefore takes the largest $\mu+1.645\,s$ over all classes, not its value where $\mu$ is largest. The bound applies point by point, so it does not provide 95\% confidence jointly over all configurations.

The sampling of the surrogate model is efficient, since the samples are placed near the boundary. Nevertheless, its estimation can be wrong near the boundary. The predicted set of requirements is therefore compared with direct simulation, as described in Section~\ref{sec:direct}.

\subsection{Direct simulation}
\label{sec:direct}

For the CNS problem, the accuracy of the estimated boundary cannot be computed, because there is no ground truth. However, the classification of the surrogate model can still be evaluated by simulating selected points. This evaluation is called direct simulation, because the LoS probability of each point is estimated directly from its own simulation, without the surrogate model. For this purpose, sixty-four points are spread evenly over the predicted map (by a scrambled Sobol' sequence), and each is simulated with $N=10^{5}$ encounters. The direct simulation supports the surrogate model at a point when both classify it the same, either as acceptable or as unacceptable.

The single requirement is compared with further direct simulations, described in Section~\ref{sec:single}. They are placed at its corner and along two lines through the corner, on both sides of the required values. Further points are placed above the corner, where the surrogate model is not 95\% sure. Each point is compared by the one-sided 95\% upper bound of its simulated LoS probability, under the Jeffreys prior of Section~\ref{sec:blackbox}. A point is safe by direct simulation when this bound is at most $\tau$.

Note that direct simulation is not the ground truth either, since it has the same Monte Carlo error as a sample. A point with a LoS probability close to the threshold can therefore fall on either side by chance. Nevertheless, these points are not among the samples, so the comparison evaluates the surrogate model where it was not fitted. The comparison therefore tests the prediction at points where no sample was used to fit the surrogate model. The direct simulations only show whether the surrogate model agrees with simulation, and they are not added to the surrogate model.
\section{Results}
\label{sec:results}

Two experiments are carried out with the workflow of Fig.~\ref{fig:workflow}. The first compares the four correlation techniques of Table~\ref{tab:mixed_methods} on two analytical test-cases, in Section~\ref{sec:toy}. The second applies the selected technique to the CNS problem and compares its result with direct simulation, in Sections~\ref{sec:cns_requirement_estimation} and~\ref{sec:single}. Both experiments use the continuous correlation function of Eq.~\eqref{eq:sq_exp}. The LSE starts from one initial sample per category, 36 in all, and adds one sample per iteration. Each new sample is the candidate with the largest straddle among a fixed set of Sobol' points per category. There are 256 candidate points per category for the test-cases and 4096 for the CNS problem. The stopping criterion is a fixed number of samples, given for each experiment.

\subsection{Analytical test-cases}
\label{sec:toy}

The four correlation techniques are compared on two analytical test-cases with a known sublevel set, as described in \ref{app:testcases}. As in the CNS campaign, both test-cases have three continuous variables and three discrete variables with 36 categories. The \emph{Goldstein test-case} \citep{pelamatti_overview_2020} has one smooth boundary per category. On the other hand, the \emph{Himmelblau test-case} \citep{moss_bayesian_2023} has a more complex boundary, with several small regions with steep sides per category. Each technique is run with 10 seeds, with 250 samples for Goldstein and 500 for Himmelblau.

Two metrics are used to compare the correlation techniques. The first is the F1 score, which shows how well the sublevel set is estimated. Unlike the accuracy, it is zero for a surrogate model that misses every region of a small sublevel set. This metric requires the ground truth label, therefore it is available for the test-cases only. The second is the maximum straddle of Eq.~\eqref{eq:max_straddle}, a proxy for convergence. It reflects the uncertainty of the surrogate model, not its error against the ground truth.

\begin{figure}[htbp]
\centering
\includegraphics[width=0.8\textwidth]{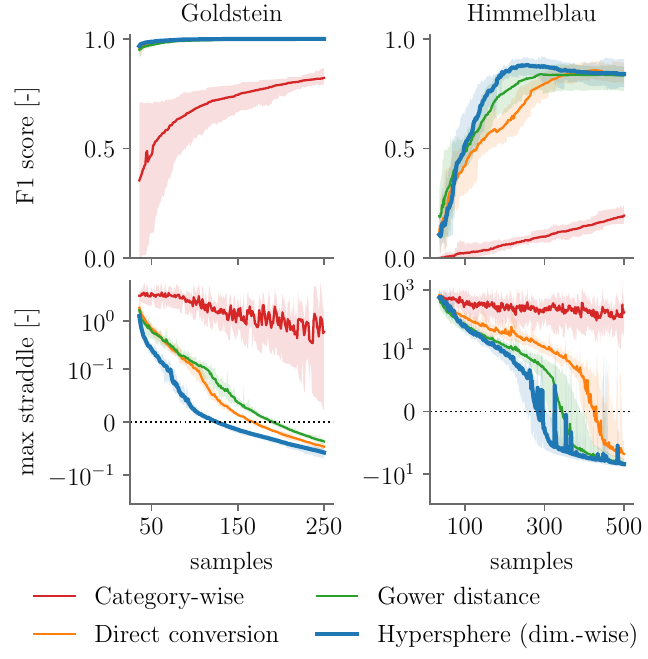}
\caption{F1 score on the test grid (top) and maximum straddle (bottom) against samples, for the four surrogate models of Table~\ref{tab:mixed_methods}. Lines: mean over 10 seeds. Bands: minimum to maximum. Thick line: dimension-wise hypersphere. The straddle axis is linear near zero, logarithmic above.}
\label{fig:toy_f1}
\end{figure}

Fig.~\ref{fig:toy_f1} shows that direct conversion, the Gower distance and the dimension-wise hypersphere decomposition converge to the same F1 score on each test-case. The category-wise model stays far below them. This happens because with the category-wise model each of its surrogate models learns only from the samples in its own category. The other three techniques correlate the categories, thus a sample in one category also informs the others. This confirms the advantage of correlating the categories. Of these three, the dimension-wise hypersphere decomposition reaches this F1 score with the fewest samples. For the three techniques, the maximum straddle reaches below zero on both test-cases. Despite that, on the Himmelblau test-case, the surrogate model converges without reaching an F1 score of 1.

\begin{figure}[htbp]
\centering
\includegraphics[width=\textwidth]{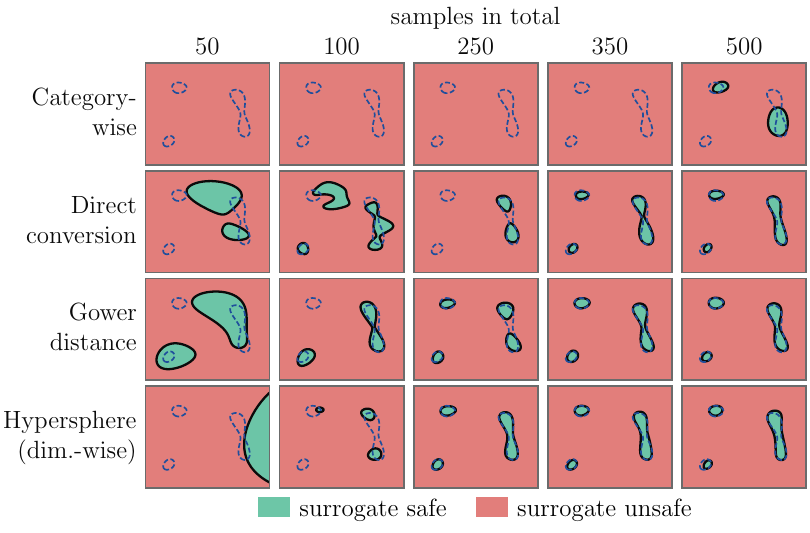}
\caption{Himmelblau test-case in one category, per surrogate model (rows) and number of samples (columns). Fills: surrogate safe or unsafe. Surrogate boundary (\protect\surrline), true boundary (\protect\truthline).}
\label{fig:toy_himmelblau}
\end{figure}

The complexity of the boundary also limits the final F1 score. It is lower on Himmelblau than on Goldstein, about 0.84 against almost 1, even with twice the samples. The boundary of Himmelblau consists of several small closed curves, as shown in Fig.~\ref{fig:toy_himmelblau} for one category. The surrogate model has to estimate each region separately, while the one smooth boundary of Goldstein is alike across categories. The same representation for Goldstein, and the final fit of all four techniques in four representative categories of both test-cases, are shown in \ref{app:testcases}.

The analytical test-cases provide two takeaways for the CNS requirement estimation. First, the hypersphere decomposition is used, because it needs the fewest samples. Fewer samples are preferable since each sample is a costly simulation. Second, the maximum straddle is used as a proxy for convergence, because the boundary of the CNS campaign is not known beforehand. A positive value shows that the boundary is not yet resolved, but a negative value does not prove that it is correct.

\subsection{The CNS requirement estimation}
\label{sec:cns_requirement_estimation}

\begin{figure}[htbp]
\centering
\includegraphics[width=0.6\textwidth]{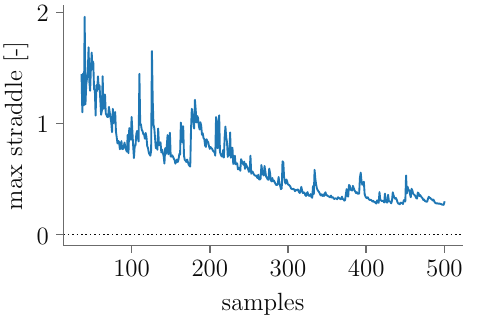}
\caption{The maximum straddle of Eq.~\eqref{eq:max_straddle} against the number of samples of the campaign.}
\label{fig:straddle_campaigns}
\end{figure}

Fig.~\ref{fig:straddle_campaigns} shows that the campaign has not converged after 500 samples, as the maximum straddle is still positive. More samples potentially improve the estimation since it is still going down. Nevertheless, we stop here because each sample is costly.

\begin{figure}[htbp]
\centering
\includegraphics[width=\textwidth]{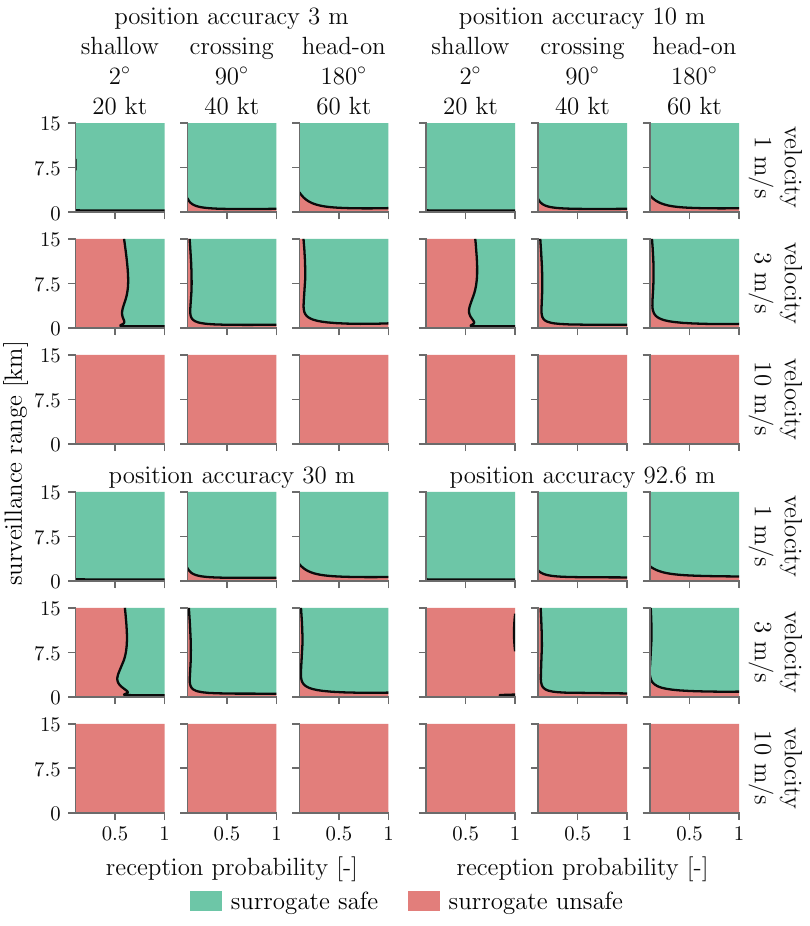}
\caption{The surrogate model in all 36 categories, at one relative heading per speed class. Blocks: position accuracy. Rows: velocity accuracy. Columns: encounter and speed class. Black line: surrogate boundary.}
\label{fig:categories}
\end{figure}

Fig.~\ref{fig:categories} shows the surrogate model in all 36 categories. The figure has one block of $3\times3$ panels per position accuracy. Within each block, the rows represent the velocity accuracies and the columns are the speed classes. The relative heading remains a continuous variable, but each speed class is shown at one relative heading so that the figure stays readable. The slow shallow encounter, $2^{\circ}$ at 20~kt, has a low relative speed and is one of the hardest encounters \citep{rahman_uncertainty_2026}. The fast head-on encounter, $180^{\circ}$ at 60~kt, has the highest relative speed, where the surveillance range matters most. The encounter of $90^{\circ}$ at 40~kt is an intermediate case between the two.

Fig.~\ref{fig:categories} shows that a velocity accuracy of 10~m/s is never acceptable, regardless of the values of the other variables. The reason is the speed of the aircraft in this study, 20, 40 and 60~kt. An error of 10~m/s is about 32\% of 60~kt, or 30.9~m/s, and almost equal to the speed at 20~kt. The velocity estimate is then dominated by its error, so the entire conflict detection and resolution is no longer reliable. In this study, the velocity accuracy must therefore be 3~m/s or better. For faster aircraft, the result can differ.

The position accuracy has a much smaller effect on the LoS probability. Between 3, 10 and 30~m, the boundary hardly differs. This small effect can be attributed to the MVP algorithm. Under position uncertainty, MVP still increases the distance at the closest point of approach, which reduces the reversal manoeuvres that lower safety as explained by \citet{rahman_uncertainty_2026}. Only a position accuracy of 92.6~m with 3~m/s shrinks the acceptable region of the shallow encounter significantly to a small part. However, this small acceptable part is close to the boundary, so its prediction is uncertain. Conservatively, a position accuracy of 30~m or better is therefore required performance.

Once the position and velocity accuracies are set, the requirement reduces to the reception probability and the surveillance range. The two remaining variables, the relative heading and the speed class, describe the encounter geometry. The encounter geometry cannot be chosen in operation. The requirement on the reception probability and the surveillance range is therefore based on the worst case over all encounters considered.

\begin{figure}[htbp]
\centering
\includegraphics[width=0.7\textwidth]{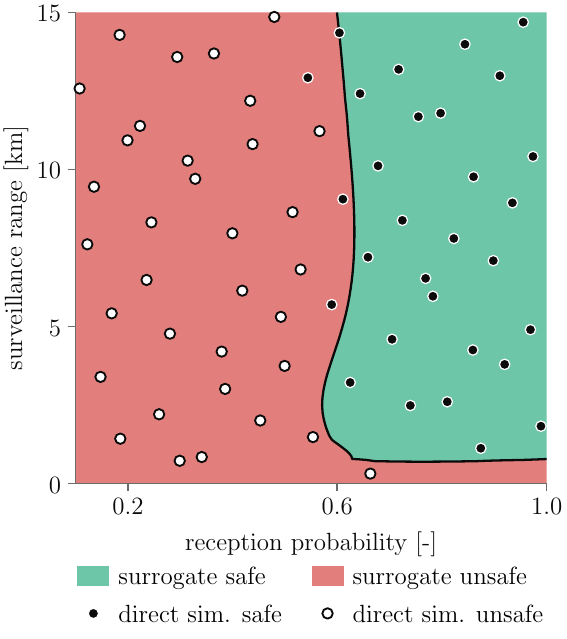}
\caption{The predicted set of requirements for position accuracies of 3 to 30~m and velocity accuracies of 1 and 3~m/s, for every heading and speed class. Black line: surrogate boundary. Markers: 64 direct simulations at 30~m and 3~m/s, the higher of both ends.}
\label{fig:requirement}
\end{figure}

Fig.~\ref{fig:requirement} shows this worst case over the six remaining pairs of accuracy classes, a position accuracy of 3 to 30~m and a velocity accuracy of 1 or 3~m/s. The position accuracy of 92.6~m and the velocity accuracy of 10~m/s are excluded. Below a reception probability of about 0.6, no surveillance range is acceptable. This limit is set by the shallow encounter of Fig.~\ref{fig:categories}. Below a surveillance range of about 0.7~km, no reception probability is acceptable. This limit is set by the head-on encounter. At this surveillance range, the head-on encounter leaves only about 9~s between the first message and a LoS. This time does not yet account for the manoeuvrability of the aircraft, but it already shows how little time is available to react. With a reception probability below one and the navigation accuracy considered, the first message can arrive later and contain errors. Less time is then left to react, and the manoeuvre is based on uncertain states.

Aside from the safe and unsafe regions, Fig.~\ref{fig:requirement} also shows direct simulations at 64 CNS combinations. These combinations were selected using a scrambled Sobol' sequence over the reception probability and surveillance range, both on linear scales. Position and velocity accuracy bounds were fixed at 30~m and 3~m/s. Each combination was tested at $2^\circ$ and 20~kt and at $180^\circ$ and 60~kt, using $10^5$ Monte Carlo encounters per case. Each marker shows the larger estimated LoS probability from these two cases.

Every tested combination in the predicted safe region has an estimated LoS probability below the threshold. Three points near the boundary are predicted unsafe, but the direct estimates fall just below the threshold. Near the boundary, uncertainty in either estimate can place a point on either side of the threshold. The surrogate prediction also takes the worst case over six accuracy pairs and the evaluated heading grid across all speed classes. The direct simulations cover only one accuracy pair and two encounter cases.

\begin{figure}[htbp]
\centering
\includegraphics[width=0.85\textwidth]{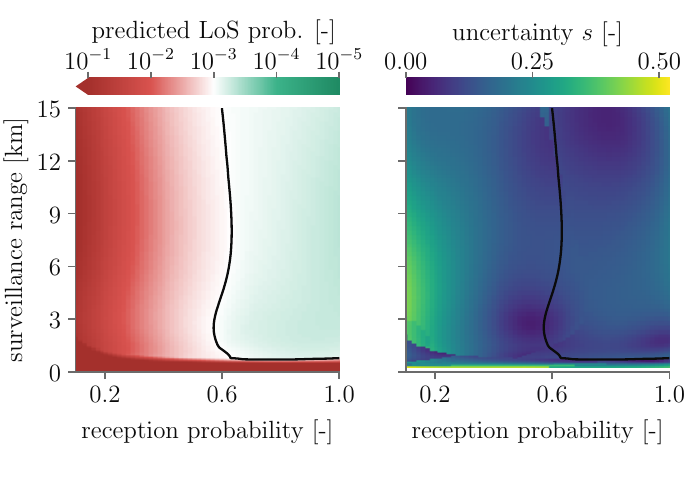}
\caption{The predicted LoS probability (left) and its uncertainty $s$ (right), for the set of Fig.~\ref{fig:requirement}. Black line: surrogate boundary.}
\label{fig:prob_uncertainty}
\end{figure}

Fig.~\ref{fig:prob_uncertainty} shows the predicted LoS probability and its uncertainty in more detail. With low reception probability and short surveillance range, the predicted LoS probability reaches $10^{-1}$ or higher. This region is therefore clearly unsafe. In the safe region, the prediction remains just below the threshold, falling no lower than approximately half its value. Even with perfect reception and a long surveillance range, the shallow encounter remains close to the threshold because of navigation uncertainty. Position and velocity accuracy therefore remain important.

The uncertainty $s$ is smallest along the predicted boundary, where most samples are placed. On the boundary itself, the predicted LoS probability equals the threshold, so even a small uncertainty $s$ can place a point on either side. At a low reception probability, the uncertainty is large, but the predicted LoS probability is far above the threshold. These points are therefore unsafe with 95\% confidence. In the safe region, the uncertainty is smaller, but so is the distance to the threshold. Most of the safe region is therefore safe within one $s$, but only a small part of it with 95\% confidence. For this reason, the single requirement is chosen inside the 95\% confidence set and compared with direct simulation in Section~\ref{sec:single}.

\subsection{The single requirement}
\label{sec:single}

\begin{figure}[htbp]
\centering
\includegraphics[width=0.8\textwidth]{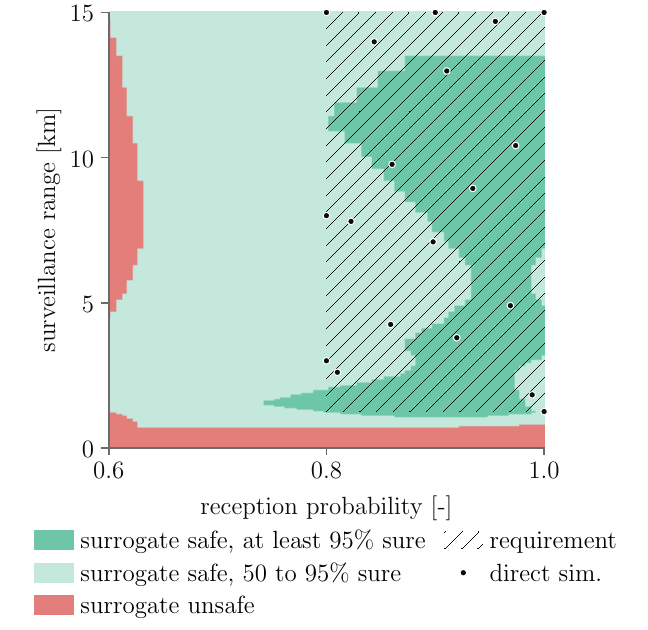}
\caption{The single requirement (hatched), on the worst case over all included classes and headings, by confidence. Dots: direct simulation above the corner.}
\label{fig:single}
\end{figure}

Fig.~\ref{fig:single} zooms into Fig.~\ref{fig:requirement} and classifies the safe region by the confidence of the surrogate model. The chosen single requirement is a reception probability of at least 0.8 and a surveillance range of at least 1.25~km, for a position accuracy of 30~m or better and a velocity accuracy of 3~m/s or better. At this CNS performance, the surrogate model is 95\% sure that the LoS probability is at most $10^{-3}$. Above the corner, however, some regions are not 95\% sure, although the reception probability and surveillance range are higher and the predicted LoS probability is below $10^{-3}$.

\begin{figure}[htbp]
\centering
\includegraphics[width=\textwidth]{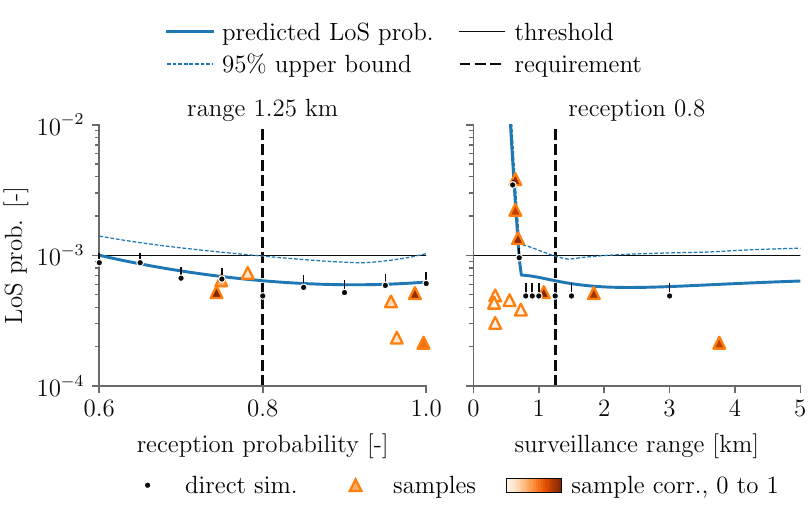}
\caption{The worst case along the two edges of the requirement in Fig.~\ref{fig:single}. Dots: direct simulation, bar up to its one-sided 95\% bound.}
\label{fig:single_slices}
\end{figure}

Fixing one parameter at the chosen requirement value and varying the other defines a slice through the requirement map of Fig.~\ref{fig:single}. Fig.~\ref{fig:single_slices} shows the two slices through the corner. For instance, along the slice at a reception probability of 0.8, the surrogate model is 95\% sure that the LoS probability is at most $10^{-3}$ only between 1.22 and 2.0~km. Along the slice at a surveillance range of 1.25~km, it is 95\% sure only up to a reception probability of 0.99. This is despite the expectation that a longer surveillance range and a higher reception probability result in a lower LoS probability. The lower certainty potentially results from the lack of samples near these slices.

Fig.~\ref{fig:single_slices} also shows the samples near each slice that were used to fit the surrogate model, with a velocity accuracy of 3~m/s and a position accuracy of 3 to 30~m. Not all of these samples contribute equally to the certainty of the prediction along the slice. Each sample is shaded by its correlation with the point on the line at the same reception probability or surveillance range. A sample with a correlation close to 1 reduces the uncertainty of the prediction more than one close to 0. Therefore, additional samples close to these slices would increase the confidence of the surrogate model.

Besides the uncertainty of the surrogate model, direct simulation offers an independent comparison. Fig.~\ref{fig:single_slices} shows each direct simulation with its one-sided 95\% upper bound. Direct simulation is more certain than the surrogate model that these points above the requirements are safe. Direct simulation and the surrogate model therefore together support that a reception probability of at least 0.8 and a surveillance range of at least 1.25~km, with a position accuracy of 30~m or better and a velocity accuracy of 3~m/s or better, result in a LoS probability of at most $10^{-3}$ at every tested point, with 95\% confidence.

The single requirement is derived from the surrogate model and checked by direct simulation. The results support the chosen values at the tested configurations, under the selected CDR system and encounter model. Section~\ref{sec:discussion} discusses the implications of the requirement and the limitations of its estimation and applicability.
\section{Discussion}
\label{sec:discussion}

\subsection{The CNS requirements}
\label{sec:discussion_cns_req}

The CNS requirements were derived from the surrogate model and checked by direct simulation. The surrogate model predicts that a velocity accuracy of 10~m/s is never acceptable within the investigated domain, regardless of the reception probability and surveillance range. A position accuracy of 92.6~m with a velocity accuracy of 3~m/s is acceptable only in a tiny predicted region in shallow encounters, and the prediction remains uncertain. Therefore, a conservative single requirement is a position accuracy of 30~m or better, a velocity accuracy of 3~m/s or better, a reception probability of at least 0.8, and a surveillance range of at least 1.25~km. At the tested configurations meeting this requirement, the one-sided 95\% upper bounds from direct simulation are at most $10^{-3}$.

The chosen requirements result from different mechanisms that constrain the CDR system. Slow shallow encounters are sensitive to position and velocity uncertainty because the relative motion between the aircraft is small. These encounters also constrain the reception probability, since the CDR system needs repeated state updates to resolve the conflict under navigation uncertainty. Fast head-on encounters instead constrain the surveillance range, because the high relative speed allows less time to detect and resolve the conflict. A higher reception probability cannot compensate for a range that provides insufficient time to manoeuvre. These mechanisms set the limits of the predicted acceptable region in Fig.~\ref{fig:requirement}, at a reception probability of about 0.6 and a surveillance range of about 0.7~km, below the chosen requirement. The chosen reception probability and surveillance range requirement, at 0.8 and 1.25 km, includes a margin above these limits, such that the pointwise one-sided 95\% upper bound from the surrogate model does not exceed $10^{-3}$ at its corner across the evaluated accuracy classes and encounters.

\subsection{Target level of safety}
\label{sec:discussion_safety_target}

The assumed target is the probability that a conflicting encounter ends in a loss of separation, for a given CDR system. Target levels of safety are typically stated per flight hour, and for drone-to-drone encounters the final concern is the risk to people on the ground. Translating the target into a ground risk requires the rate of conflicts that remain after strategic separation, the probability that a loss of separation leads to a collision after accounting for collision avoidance, and the consequences on the ground. Together, these would result in an estimate of the fatality rate per flight hour.

A stricter target can be assessed within the same framework, but more Monte Carlo encounters are needed at each sample to maintain comparable relative precision. The Gaussian process reduces the number of sample points that need to be simulated, but does not reduce the simulation effort at each of them. Rare-event techniques, such as importance sampling or multilevel splitting, could reduce this effort and make stricter targets more practical to assess. The overall LSE workflow could remain the same, provided that the uncertainty supplied to the surrogate is calculated for the chosen estimator and the Gaussian observation-noise approximation remains appropriate.

\subsection{Mixed-variable level-set estimation}
\label{sec:discussion_lse}

The analytical test-cases show that modelling correlations between categories improves the estimated boundary. The dimension-wise hypersphere achieved this with fewer samples than the other correlation techniques tested and was therefore selected for the CNS study. Correlating categories allows a sample in one category to update predictions in the others, while the straddle acquisition function places samples near the requirement boundary. Together, these features concentrate the simulation samples on learning the boundary across the continuous and discrete variables.

Mixed-variable LSE can locate the requirement boundary more efficiently than fixed-variable sweeps or random sampling. Fixed-variable sweeps explore separate slices of the design space and require repetition when the fixed values change. Random sampling selects points without considering whether the surrounding region is already classified with sufficient confidence. LSE selects simulation points where uncertainty around the boundary remains high, while category correlations allow information sharing across categories. These features concentrate simulation effort on resolving the boundary across the mixed-variable space. However, the efficiency advantage over fixed-variable sweeps and random sampling was not directly tested in this study.

\subsection{Limitations and future work}
\label{sec:discussion_limitations}

The derived requirements apply to the CDR system, encounter and uncertainty models considered in this study. The CDR system uses state-based conflict detection, MVP resolution and probabilistic free-to-revert recovery, with a protected-zone radius of 150~m, a look-ahead time of 300~s and a turn rate of at most 15~deg/s. A different CDR system or different parameters would likely result in different CNS requirements. Nevertheless, the same mixed-variable LSE framework can derive the requirements for other selected CDR systems. Future work could extend the requirement map by including further CDR and operational parameters in the mixed-variable LSE. These could include the protected-zone radius, the look-ahead time, the manoeuvrability and the CDR algorithm. A separation margin could also be added to the radius used by the CDR system, while LoS is still evaluated with the original protected-zone radius. Such an extension would show how the CNS requirements, and the margin needed to meet the safety target, vary with these parameters.

The encounter and uncertainty models also limit the applicability of the numerical requirements. The worst case considered here covers only pairwise, horizontal encounters with equal initial speeds and identical CNS performance. The studied case does not account for heterogeneous aircraft, dense traffic, or interacting conflicts. Likewise, the uncertainty model assumes a constant reception probability, independent message losses and independent Gaussian navigation errors. The requirements may therefore differ when reception varies with distance, communication or navigation outages persist, or navigation errors that are correlated or non-Gaussian. These effects can alter the CDR performance and should be examined in future work.

The CNS campaign ended while the maximum straddle was still positive. Although a negative maximum straddle indicates convergence of the classification under the fitted model, the analytical test-cases show that it does not necessarily imply an accurate boundary. Direct simulations support the selected requirement at the tested configurations, but their limited coverage does not establish the entire acceptable set. The confidence intervals apply only to evaluated points rather than jointly over the full region, so further simulations are needed where the proposed requirement remains uncertain.

The demonstrated efficiency is limited to the problems considered here. The analytical test-cases contain two boundary structures over the same number of variables and categories, and the more complex boundary is estimated less accurately despite a larger sampling budget. This shows that the required effort depends on the structure of the acceptable set, as well as the size of the design space. Further work is needed to assess how the method scales with additional variables and categories, particularly when the acceptable set contains small or disconnected regions.
\section{Conclusion}
\label{sec:conclusion}

This study formulated CNS requirements as a set of acceptable CNS combinations for a specified CDR system. Each combination must meet the target LoS probability across the encounter domain. Mixed-variable LSE estimated this set across the different continuous and discrete variables. The analytical test-cases showed that correlating categories improves boundary estimation, with the dimension-wise hypersphere requiring the fewest samples.

Improvements in one CNS component cannot always compensate for limitations in another. Velocity uncertainty distorts the predicted encounter geometry, especially when the error is large compared to the relative speed. Shallow encounters constrain reception probability, while fast head-on encounters constrain surveillance range. The CNS requirement must therefore combine sufficient navigation accuracy, reliable state updates, and enough surveillance range to cover all the encounter geometries considered.

For the selected CDR system and settings, the requirement is at least 0.8 reception probability and 1.25~km surveillance range, with position and velocity accuracy bounds of 30~m and 3~m/s or better. Separate direct simulations supported a LoS probability of at most $10^{-3}$ at the tested combinations. However, the surrogate model uncertainty remains high in some regions. The direct simulations cover only selected points and provide independent checks at the tested combinations of the surrogate model.

The proposed mixed-variable LSE framework concentrates simulations near uncertain boundary regions and shares information between categories. It searches across the design variable space without restricting the analysis to fixed-variable slices. These features offer a potential efficiency advantage over fixed-variable sweeps and random sampling, which remains to be tested directly.

\appendix
\counterwithin{figure}{section}
\counterwithin{table}{section}
\renewcommand{\thefigure}{\Alph{section}.\arabic{figure}}
\renewcommand{\thetable}{\Alph{section}.\arabic{table}}
\section{The analytical test-cases}
\label{app:testcases}

Both test-cases have three continuous variables $x_1, x_2, x_3$ and three discrete variables: two ordinal variables with 4 and 3 levels and a nominal variable $c \in \{1, 2, 3\}$, giving $4 \times 3 \times 3 = 36$ categories. The discrete variables enter as offsets or scalings of the continuous ones, so the response surfaces of different categories are similar but not equal, and their correlations are positive and graded. In both cases the sublevel set is the region where the response $y$ is at most the threshold, and the superlevel set is the rest.

\paragraph{Goldstein test-case} The base is the polynomial of \citet[Eq.~(36)]{pelamatti_overview_2020},
\begin{equation}
\begin{aligned}
h_{\mathrm{G}}(x_1, x_2, x_3, x_4) ={}& 53.3108 + 0.184901\,x_1 - 5.02914 \times 10^{-6}\,x_1^3 \\
& + 7.72522 \times 10^{-8}\,x_1^4 - 0.0870775\,x_2 - 0.106959\,x_3 \\
& + 7.98772 \times 10^{-6}\,x_3^3 + 0.00242482\,x_4 \\
& + 1.32851 \times 10^{-6}\,x_4^3 - 0.00146393\,x_1 x_2 \\
& - 0.00301588\,x_1 x_3 - 0.00272291\,x_1 x_4 \\
& + 0.0017004\,x_2 x_3 + 0.0038428\,x_2 x_4 - 0.000198969\,x_3 x_4 \\
& + 1.86025 \times 10^{-5}\,x_1 x_2 x_3 - 1.88719 \times 10^{-6}\,x_1 x_2 x_4 \\
& + 2.50923 \times 10^{-5}\,x_1 x_3 x_4 - 5.62199 \times 10^{-5}\,x_2 x_3 x_4 ,
\end{aligned}
\end{equation}
with $x_1, x_2 \in [0, 100]$ and $x_3 \in [45, 55]$ continuous, and $x_4 \in \{44, 48, 52, 56\}$ and $d \in \{0, 1, 2\}$ ordinal. The response is
\begin{equation}
y = h_{\mathrm{G}}\!\left(x_1 + 100\,a_c,\; x_2 + 100\,b_d,\; x_3,\; x_4\right),
\end{equation}
where the nominal variable shifts $x_1$ by $100\,a_c$, with $a = (0,\, 0.30,\, -0.05)$, and $d$ shifts $x_2$ by $100\,b_d$, with $b = (0,\, 0.10,\, 0.20)$.
The threshold is the 0.55 quantile of $y$ over 512 random points of the design space, $47.91$, so the sublevel set covers about half of it, with one smooth boundary per category.

\paragraph{Himmelblau test-case} The base is Himmelblau's function, lowered by 15 as in \citet{moss_bayesian_2023},
\begin{equation}
h_{\mathrm{H}}(u, v) = \left(u^2 + v - 11\right)^2 + \left(u + v^2 - 7\right)^2 - 15 ,
\end{equation}
whose sublevel set $h_{\mathrm{H}} \leq 0$ is four small separate regions with steep sides. With $x_1, x_2 \in [-6, 6]$ and $x_3 \in [-1, 1]$ continuous, and $z \in \{0, 1, 2, 3\}$ and $d \in \{0, 1, 2\}$ ordinal, the response is
\begin{equation}
y = (1 + 0.1\,d)\, h_{\mathrm{H}}\!\left(x_1 - x_3,\; x_2 + e_c\right) + 15\,(0.06\,d - 0.08\,z),
\end{equation}
with offsets $e = (0,\, 0.8,\, -0.3)$ for the nominal variable and threshold $0$. The continuous variable $x_3$ moves the regions along $x_1$, $z$ enlarges them, $d$ shrinks them and steepens their sides, and $c$ moves them along $x_2$, so every category keeps four small regions.

\begin{figure}[htbp]
\centering
\includegraphics[width=\textwidth]{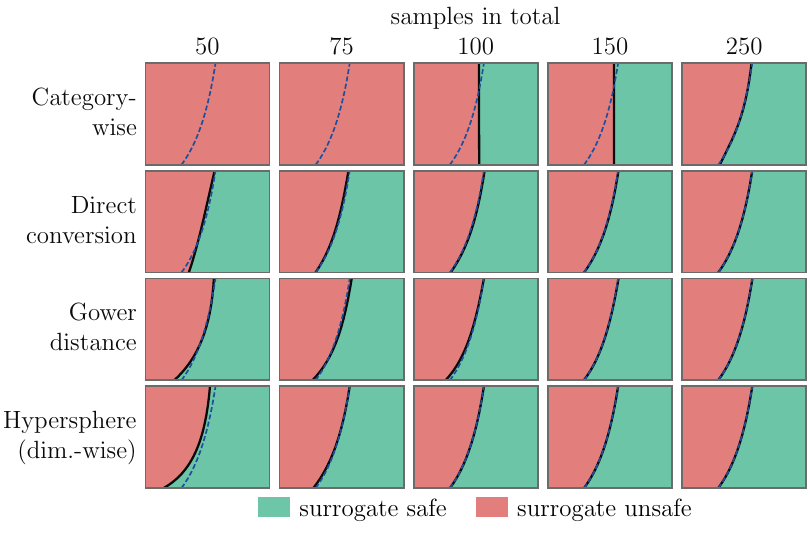}
\caption{Goldstein test-case in one category, per surrogate model (rows) and number of samples (columns). Fills: surrogate safe or unsafe. Surrogate boundary (\protect\surrline), true boundary (\protect\truthline).}
\label{fig:toy_goldstein}
\end{figure}

Fig.~\ref{fig:toy_goldstein} shows the Goldstein test-case in the same category and layout as Fig.~\ref{fig:toy_himmelblau}. The three techniques that share information place the boundary close to the true one after 50 samples, with one sample in this category. The category-wise model needs 250 samples, 12 of them in this category.

\begin{figure}[htbp]
\centering
\includegraphics[width=\textwidth]{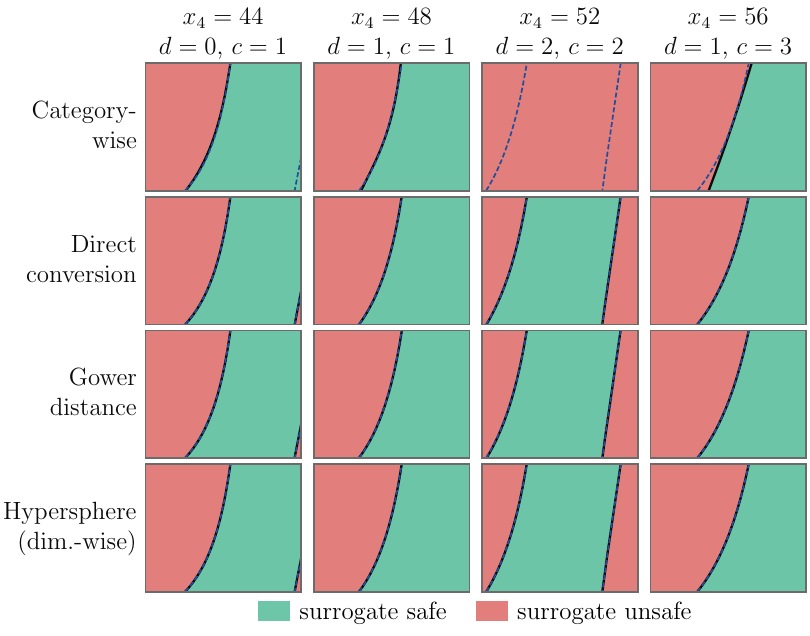}
\caption{Goldstein test-case after 250 samples, per surrogate model (rows) in four categories (columns). Fills: surrogate safe or unsafe. Surrogate boundary (\protect\surrline), true boundary (\protect\truthline).}
\label{fig:toy_final_goldstein}
\end{figure}

\begin{figure}[htbp]
\centering
\includegraphics[width=\textwidth]{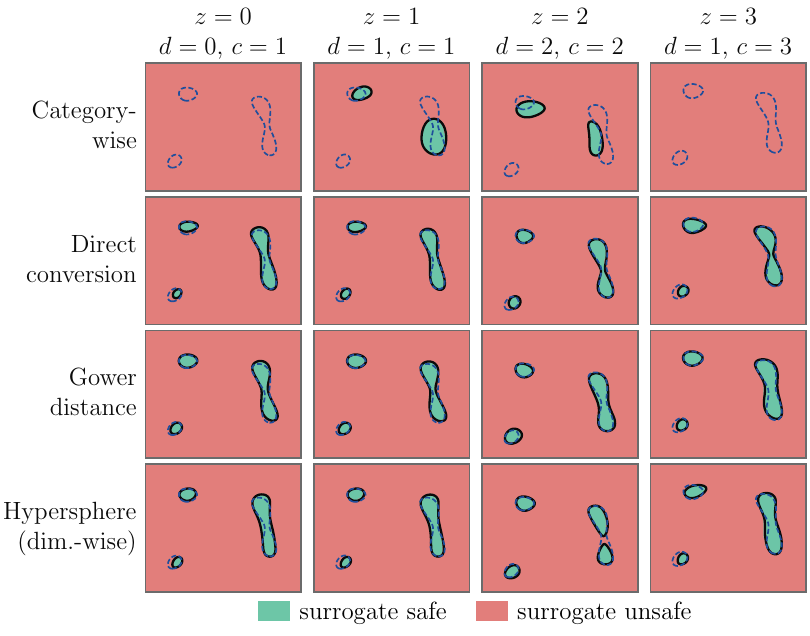}
\caption{Himmelblau test-case after 500 samples, per surrogate model (rows) in four categories (columns). Fills: surrogate safe or unsafe. Surrogate boundary (\protect\surrline), true boundary (\protect\truthline).}
\label{fig:toy_final_himmelblau}
\end{figure}

Figs.~\ref{fig:toy_final_goldstein} and~\ref{fig:toy_final_himmelblau} show the final fit of the four surrogate models in four categories, after 250 samples for Goldstein and 500 for Himmelblau. The four categories differ in every discrete variable. The three techniques that share information estimate the boundary in every category shown. The category-wise model misses the sublevel set in one Goldstein category and in two Himmelblau categories. On Himmelblau, the three other models find every small region, but their boundaries are close to the true ones without matching them.

\newpage

\section*{Declaration of Competing Interests}
\noindent
The authors declare that they have no known competing financial interests or personal relationships that could have appeared to influence the work reported in this paper.

\section*{CRediT Authorship Contribution Statement}
\noindent
\textbf{Muhammad Fazlur Rahman:} Conceptualization, Data Curation, Formal Analysis, Investigation, Methodology, Resources, Software, Validation, Visualization, Writing (Original Draft).
\textbf{Kemas Zakaria:} Conceptualization, Formal Analysis, Investigation, Methodology, Supervision, Writing (Review and Editing).
\textbf{Joost Ellerbroek:} Conceptualization, Supervision, Writing (Review and Editing).
\textbf{Jacco Hoekstra:} Conceptualization, Supervision, Writing (Review and Editing).

\section*{Data and Code Availability}
\noindent
The code used for simulations and analysis is available on GitHub: \\
\url{https://github.com/fazlurnu/CDaRR/} (simulator) and \\
\url{https://github.com/fazlurnu/MixedVarLSE/} (surrogate model, sampling and the analytical test-cases)

\section*{Declaration of generative AI and AI-assisted technologies in the manuscript preparation process}

\noindent
During the preparation of this work, the author(s) used ChatGPT and Claude to assist in analysing mathematical derivations included in the manuscript. These tools were also used to check spelling, ensure consistency in verb usage, and improve the flow of text in selected sections. The author(s) reviewed and edited all AI-generated content and take full responsibility for the final version of the publication.

\section*{Acknowledgements}
\noindent
This research received no specific grant from any funding agency in the public, commercial, or not-for-profit sectors.

\bibliographystyle{elsarticle-harv}
\bibliography{reference}

\end{document}